**Title:**

# The Effects of Spectral Anisotropy in Tensor-Valued Diffusion Encoding

**Authors & Affiliations:**

[ƚ]Jake Hamilton[1,2], [ƚ]Ricardo Rios-Carrillo[1], Cole Hoover[1], Sam Laxer[1,2], Ravi S. Menon[1,2], Arthur Brown[3,4], Corey A. Baron[1,2]

[1]Centre for Functional and Metabolic Mapping (CFMM), Robarts Research Institute, Western University, London, Canada

[2]Department of Medical Biophysics, Schulich School of Medicine and Dentistry, Western University, London, Canada

[3]Translational Neuroscience Group, Robarts Research Institute, Schulich School of Medicine and Dentistry, Western University, London, Canada

[4]Department of Anatomy & Cell Biology, Schulich School of Medicine and Dentistry, Western University, London, Canada

**Corresponding Author:**

Corey A. Baron

corey.baron@uwo.ca

[ƚ]Jake Hamilton and Ricardo Rios-Carrillo contributed equally to this work

# Abstract

**Purpose:** To investigate how spectral anisotropy (SA) in spherical tensor encoding (STE) influences diffusion MRI (dMRI) metrics.

**Theory and Methods:** A theoretical framework was developed to describe how SA can bias dMRI metrics due to frequency-dependent diffusion. We show that diffusivity bias arises due to non-linear diffusivity frequency-dependence, whereas diffusional variance ($2^{nd}$ cumulant of the diffusivity distribution) bias arises from a combination of rotational variance and frequency-dependence of isotropic diffusional variance. To test these predictions, we performed Monte Carlo simulations and acquired data on a 15.2 T MRI in *ex vivo* mouse brains using linear tensor encoding (LTE) at multiple frequencies together with spectrally isotropic and anisotropic STE waveforms.

**Results:** Simulations and experiments demonstrated that SA biases STE diffusivity when diffusivity varies non-linearly with frequency. The sign of the bias depended on the convexity of $D(\omega)$; concave and convex $D(\omega)$ cause negative and positive biases, respectively. In the brain, concave $D(\omega)$ was observed resulting in detectable reductions in STE diffusivity due to SA. For diffusional variance, simulations and experiments show that isotropic diffusional variance frequency-dependence was the dominant source of bias, while rotational variance contributed comparatively little. STE SA consistently reduced diffusional variance across brain regions. These biases propagated into measurable differences in kurtosis and microscopic anisotropy between STEs.

**Conclusion:** Spectral anisotropy can be a source of bias in tensor-valued dMRI metrics originating predominantly from non-linear frequence-dependence of diffusivity and isotropic diffusional variance. These findings demonstrate the importance of considering spectral properties beyond average frequency content in STE waveform design.

# 1 | Introduction

Diffusion MRI (dMRI) provides a powerful means of probing tissue microstructure well beyond the nominal imaging resolution. By sensitizing the MR signal to the random motion of water molecules, dMRI captures information related to cellular size, shape, packing density, and structural organization [1]. Conventional approaches such as diffusion tensor imaging (DTI) [2] and diffusional kurtosis imaging (DKI) [3,4] have been widely applied in neuroscience and clinical research, where they have demonstrated sensitivity to microstructural alterations associated with development, aging, injury, and disease [5–7]. Despite their sensitivity, these techniques suffer from limited specificity as many distinct microstructural changes can produce similar alterations in DTI and DKI metrics, challenging biological interpretation [8].

One strategy to improve microstructural specificity is biophysical modelling, where the dMRI signal is decomposed into contributions from multiple tissue compartments [8–11]. While these models can provide more specific parameters, they have challenges both in their assumptions and degeneracy in the fitting process [12]. A complementary strategy is to improve microstructural specificity at the acquisition stage by utilizing more sophisticated encoding strategies. Two ways of doing so are using oscillating gradients to probe time-/frequency-dependent diffusion [13] and tensor-valued diffusion encoding to probe microscopic anisotropy [14–16]. Time-/frequency-dependent dMRI allows probing diffusion processes at various length scales to gain greater sensitivity to axon caliber variations, cell size/density, and membrane permeability [17–19]. Tensor-valued diffusion encoding uses combinations of different b-tensor shapes, commonly linear and either planar or spherical tensor encoding (LTE/PTE/STE), to separate diffusional variance into anisotropic and isotropic sources and estimate microscopic anisotropy [16,20].

Recent work has highlighted the importance of spectral ‘tuning’ (matching frequency content), where differences in spectral content between LTE and STE waveforms has shown to produce bias in microscopic anisotropy estimates due to time-/frequency-dependent diffusion [21–24]. Matching the spectral trace (average frequency content across encoding axes) between waveforms has shown to be key in producing unbiased estimates of microscopic anisotropy [21,25,26]. Another important but less studied factor is the impact of spectral anisotropy (SA) in the STE waveform itself, referring to differences in frequency content across encoding axes [23,27]. While rotation schemes have been proposed to ensure uniform directional sampling for b-tensor encoding [28,29], whether SA produces bias in computed metrics in this fully sampled situation remains unexplored.

The aim of this study is to investigate how SA in STE waveforms influences dMRI metrics. We compare spectrally isotropic and anisotropic STE waveforms, the latter being constructed from combinations of oscillating gradient LTE waveforms, enabling a controlled assessment of how differences in frequency content across axes propagate into measures of diffusivity and diffusional variance. Importantly, the STEs were constructed so they have approximately equivalent spectral trace, allowing the effect of SA to be examined independently. We show using simulations and data in *ex vivo* mouse brains that STE SA produces bias in estimates of diffusivity arising from non-linear diffusion dispersion with frequency (positive or negative, depending on convexity of $D(\omega)$), while diffusional variance bias arises from a combination of rotational variance and non-linear dispersion of isotropic diffusional variance with frequency. Further, we show that these effects propagate into experimentally measurable biases in diffusional kurtosis and microscopic anisotropy.

# 2 | Theory

## 2.1 | Background: Tensor-valued encoding and Spectral properties

While LTE probes diffusion along a single spatial direction, STE distributes encoding power (b-value) across three orthogonal axes to provide isotropic diffusion weighting [30]. Microscopic anisotropy can be estimated from the difference in powder-averaged signal attenuation between LTE and STE data [16]. In the presence of frequency-dependent diffusion, it has been shown that waveforms should have the same spectral trace (average frequency content across encoding axes) to avoid unbiased estimates of microscopic anisotropy [21–23]. A related but less explored property of non-axial b-tensors is spectral anisotropy, which refers to differences in frequency content across encoding axes. In the following sections, we show how SA can affect measures of diffusivity, variance, kurtosis, and microscopic anisotropy even when the spectral trace is matched.

## 2.2 | Diffusional Variance Decomposition

The diffusion-weighted signal from a particular waveform can be approximated by a cumulant expansion of the powder averaged signal:

$$S = S_0 e^{-bD+\frac{b^2}{2}V+\mathcal{O}b^3} \tag{1}$$

where $b$ is the b-value, $D = \langle \overline{D}^c \rangle$ is the mean diffusivity over all compartment-level mean diffusivities, and $V$ is the variance over all compartmental diffusivities across diffusion directions. Accordingly, $V$ derived from LTE can be separated into two components: one that describes the variance over compartmental mean diffusivities, $V_{iso}$, and one that describes the variance over all diffusion directions, $V_{aniso}$ [20,31]:

$$V_{LTE} = V_{aniso} + V_{iso} \tag{2}$$

For STE, under the assumption there is no rotational variance, $V_{aniso}$ vanishes, leading to a direct estimation of $V_{iso}$. Accordingly, from the difference in diffusional variance from LTE and STE acquisitions one can compute microscopic fractional anisotropy (µFA) which reflects diffusion anisotropy unconfounded by orientation dispersion [16]:

$$\mu FA = \sqrt{\frac{3}{2}}\left(1 + \frac{2}{5}\frac{D^2}{V_{aniso}}\right)^{-1/2} \tag{3}$$

## 2.3 | Frequency Dependent Diffusion

Under the Gaussian approximation, the signal contribution from a single compartment is given by:

$$\ln\frac{S^c}{S_0^c} = -\frac{1}{2\pi}\int_{-\infty}^{\infty} \|Q(\omega)\|^2 D^c(\omega)d\omega \tag{4}$$

where $Q(\omega)$ is the q-space spectra. $Q(\omega)$ is the Fourier transform of the dephasing generated by the applied gradient, $q(t) = \gamma \int_0^t g(t')dt'$. For simplicity, we will assume a delta function spectrum at $\omega_G$, leading to $\ln\frac{S^c}{S_0^c} = -bD(\omega_G)$.

Now we consider an STE waveform with q-space spectra differing across the three orthogonal encoding axes, with frequencies $\omega_{G1}$, $\omega_{G2}$, and $\omega_{G3}$, and powder averaged signal given by:

$$S_{STE} = S_0 e^{-bD_{STE}+\frac{b^2}{2}V_{STE}} \tag{5}$$

For STE, the encoding power is the same for each axis (i.e., $b/3$), and the mean diffusivity is the average of the mean diffusivities (averaged over compartments) across the three frequencies:

$$D_{STE} = \frac{D(\omega_{G1}) + D(\omega_{G2}) + D(\omega_{G3})}{3} \tag{6}$$

Analogous to the LTE case in section 2.2, $V_{STE}$ will have two contributions:

$$V_{STE} = \tilde{V}_{iso} + V_{RV} \tag{7}$$

where $\tilde{V}_{iso} = Var\left(\frac{1}{3}\sum_i D^c(\omega_{Gi})\right)$ is the variance across compartments of the mean diffusivity (i.e., variance of the compartmental diffusion tensor mean), and $V_{RV}$ is the variance across rotations of the STE waveform. The former can be expressed as:

$$\tilde{V}_{iso} = \frac{1}{9}\left(\sum_i V_{iso}(\omega_{Gi}) + 2\sum_{i<j} Cov\left(D(\omega_{Gi}), D(\omega_{Gj})\right)\right) \tag{8}$$

where $i$ and $j$ denote the gradient axes and the covariance terms quantify how the mean diffusivities from each frequency pair covary across microstructural compartments. We can rearrange this equation into:

$$\tilde{V}_{iso} = V_{iso,\omega} + V_{iso,cd} \tag{9}$$

where $V_{iso,\omega}$ quantifies the average isotropic variance from different encoding axis frequencies:

$$V_{iso,\omega} = \frac{1}{3}\sum_{i} V_{iso}(\omega_{Gi}) \tag{10}$$

and $V_{iso,cd}$ quantifies the inter-axis covariance deficit relative to perfect spectrally isotropic encoding:

$$V_{iso,cd} = \frac{2}{9}\sum_{i<j}\left(Cov\left(D^c(\omega_{Gi}), D^c(\omega_{Gj})\right) - \frac{V_{iso}(\omega_{Gi}) + V_{iso}(\omega_{Gj})}{2}\right) \tag{11}$$

Importantly, for spectrally isotropic encoding (i.e., $\omega_{G1} = \omega_{G2} = \omega_{G3}$), $V_{iso,\omega} = V_{iso}(\omega)$ and $V_{iso,cd} = 0$.

Considering an axially symmetric geometry, the second term in Eq. 7, $V_{RV}$, can be expressed as:

$$V_{RV} = \frac{2}{405}\sum_{i<j}\langle\left(\Delta D^c(\omega_{Gi}) - \Delta D^c(\omega_{Gj})\right)^2\rangle \tag{12}$$

where $\Delta D^c(\omega) = {D_{\parallel}}^c(\omega) - {D_{\perp}}^c(\omega)$ is the compartment level difference between parallel and perpendicular diffusivities. It should be noted that for heterogeneous $\Delta D(\omega)$ across compartments in a voxel, substituting $\langle\Delta D^c(\omega_{Gi})\rangle$ for $\Delta D^c(\omega_{Gi})$ in Eq. 12 gives a *lower limit* for $V_{RV}$ (for example, if one wanted to estimate $V_{RV}$ from DTI-derived $D_{\parallel}(\omega)$ and $D_{\perp}(\omega)$). The full derivation of $V_{RV}$ for 2D and 3D geometries is included in the Appendix. It is clear from this equation that $V_{RV}$ vanishes if either there is no spectral anisotropy, or if there is no microstructural diffusion anisotropy (i.e., $\Delta D(\omega) = 0$).

## 2.4 | Biases Due to Spectral Anisotropy

For this scenario we consider two STE waveforms: one that is spectrally anisotropic (SA) where the three encoding axes have different frequencies $\omega_{G1}$, $\omega_{G2}$, and $\omega_{G3}$, and one that is spectrally isotropic (SI) with an encoding frequency on each axis equal to the spectral trace of the SA case: $\omega_{SI} = (\omega_{G1} + \omega_{G2} + \omega_{G3})/3$. From Eq. 6, we can express the diffusivity difference between the two STE cases as:

$$\langle D_{SA}\rangle - \langle D_{SI}\rangle = \frac{1}{3}\sum_{i} D(\omega_{Gi}) - D(\omega_{SI}) \tag{13}$$

From this equation an important conclusion can be drawn: The magnitude and direction of diffusivity bias due to SA depends on the convexity of $D(\omega)$. If diffusivity varies linearly with $\omega$, there will be no diffusivity bias due to SA. Conversely, if $D(\omega)$ is concave (i.e., $D(\omega) \sim \omega^{0.5}$ which has been observed widely throughout the brain [32,33]), there is a negative diffusivity bias ($\langle D_{SA} \rangle < \langle D_{SI} \rangle$). Alternatively, if diffusivity varies with $\omega^2$ (e.g., fully restricted pores), there is positive diffusivity bias as $\omega^2$ is convex.

The variance difference between the two waveforms is given by:

$$\langle V_{SA} \rangle - \langle V_{SI} \rangle = \tilde{V}_{iso(SA)} + V_{RV} - \tilde{V}_{iso(SI)} \tag{14}$$

Using $V_{iso,\omega(SI)} = V_{iso}(\omega_{SI})$ and $V_{iso,cd(SI)} = 0$, we can express this as:

$$\langle V_{SA} \rangle - \langle V_{SI} \rangle = \left( V_{iso,\omega} - V_{iso}(\omega_{SI}) \right) + V_{iso,cd} + V_{RV} \tag{15}$$

or fully:

$$\begin{gathered}
\langle V_{SA} \rangle - \langle V_{SI} \rangle = \left( \frac{1}{3} \sum_{i} V_{iso}(\omega_{Gi}) - V_{iso}(\omega_{SI}) \right) \\
+ \frac{2}{9} \sum_{i<j} \left( Cov\left( D^c(\omega_{Gi}), D^c(\omega_{Gj}) \right) - \frac{V_{iso}(\omega_{Gi}) + V_{iso}(\omega_{Gj})}{2} \right) \\
+ \frac{2}{405} \sum_{i<j} \langle \left( \Delta D^c(\omega_{Gi}) - \Delta D^c(\omega_{Gj}) \right)^2 \rangle
\end{gathered} \tag{16}$$

From this equation we can see there are three variance sources due to spectral anisotropy: $V_{iso,\omega} - V_{iso}(\omega_{SI})$ which describes the frequency-dependence of isotropic variance which can be either positive or negative depending on the convexity of $V_{iso}(\omega)$; $V_{\text{iso,cd}}$, which introduces a strictly negative bias and quantifies the inter-axis covariance deficit relative to spectrally isotropic encoding; and $V_{RV}$, which is a strictly positive bias from rotational variance.

## 2.5 | Effects of Spectral Anisotropy on Diffusional Kurtosis and Microscopic Anisotropy

As we have shown that SA can affect measures of both diffusivity and diffusional variance, it can also have effects on diffusional kurtosis:

$$K \equiv 3 \frac{V}{D^2} \tag{17}$$

However, the difference in diffusional kurtosis between SA and SI STEs will have mixed effects of both diffusivity and diffusional variance bias. Nonetheless, this can also lead to differences in µFA estimation where we can re-express Eq. 3 in terms of kurtosis as:

$$\mu FA = \sqrt{\frac{3}{2}} \left(1 + \frac{6}{5K_{aniso}}\right)^{-1/2} \tag{18}$$

For example, if SA causes a positive kurtosis bias, this will result in $µFA_{SA} < µFA_{SI}$ as µFA relies on the difference in kurtosis from LTE and STE data.

# 3 | Methods

## 3.1 | Gradient Waveforms

Five gradient waveform shapes were used for simulations and *ex vivo* data acquisition (**Figure 1**). Three LTE waveforms were used including a pulsed gradient and two oscillating gradient waveforms. The SA STE waveform was constructed by scaling each LTE waveform with frequency centroids ranging 9.2-98.8 Hz (mean frequency content of 52.0 Hz). The SI STE was constructed similar to [34] with frequency centroids ranging 47.5-47.7 Hz (mean frequency content of 47.6 Hz). For simulations, we additionally included triple diffusion encoding (TDE) waveforms at each LTE frequency to enable calculation of all terms in Eq. 16 (**Figure S1**).

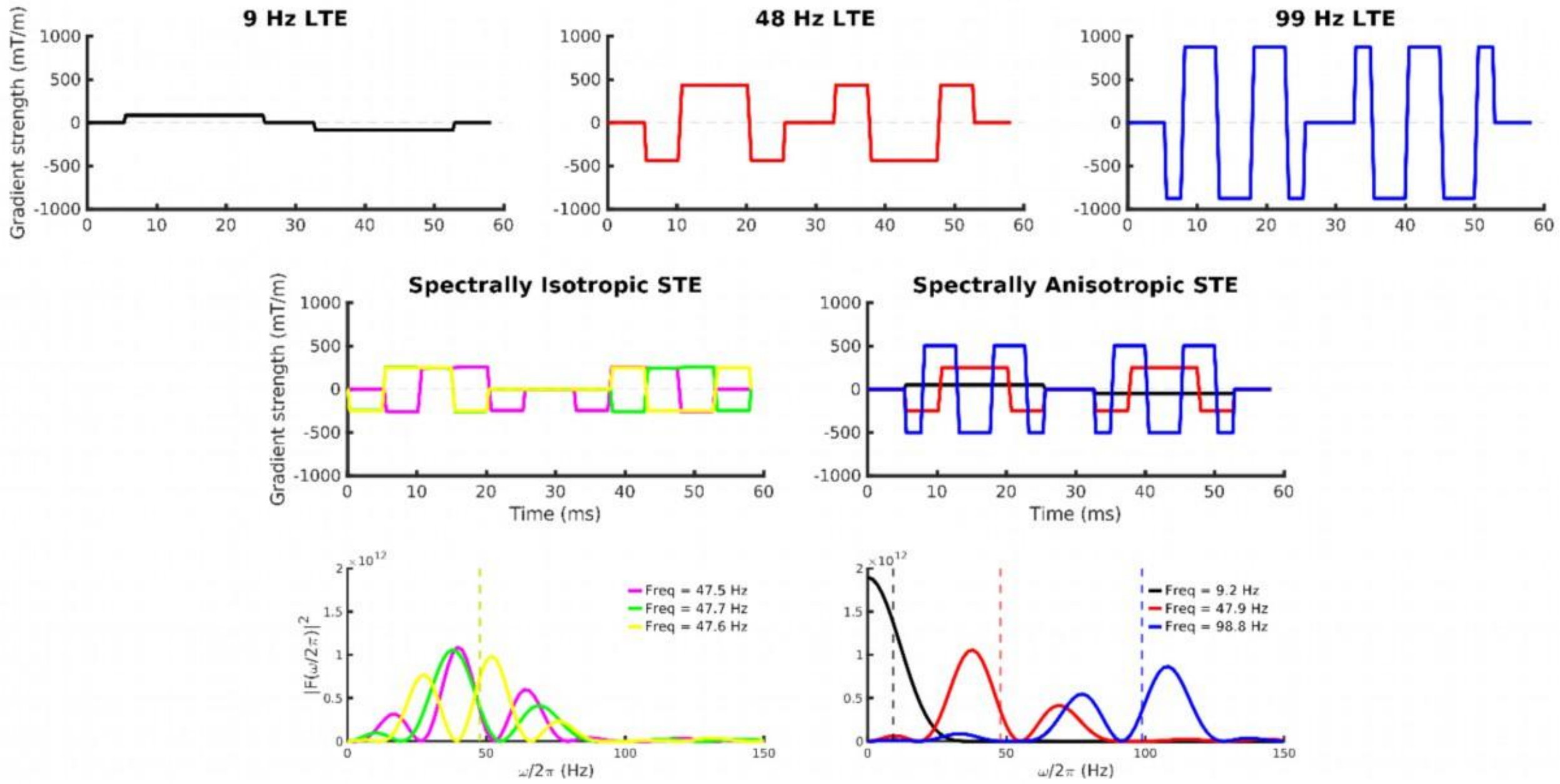

***Figure 1. Linear (LTE) and spherical tensor encoding (STE) gradient waveforms.*** *Effective gradient waveforms shown for pulsed (9 Hz) and oscillating gradient (48 and 99 Hz) LTEs and spectrally isotropic and anisotropic STEs. Power spectra show frequency content and centroid frequency (dashed lines) along each axis of the STEs shown above.*

## 3.2 | Simulations

Monte Carlo random walk simulations were performed using Disimpy v0.3.0 [35] in the intracellular space of impermeable compartments with each substrate having periodic boundary conditions (**Figure S2**). We used 6 substrates: 3 with 1200 parallel cylinders along the z axis (gamma-distributed radii, mean ± SD 1.44 ± 0.59, 1.52 ± 0.69 and 2.29 ± 1.01 µm) and 3 with approximately 1340 spheres (1.47 ± 0.54, 1.51 ± 0.59 and 2.50 ± 0.95 µm). In addition, we generated a separate set of single-cylinder simulations with radii ranging from 0.5 to 6 µm. Each simulation used 1,000,000 random walkers diffusing for 48,000 steps (2.9 µs step duration). Intrinsic diffusivity was 1 $µm^2/ms$ to approximate an *ex vivo* setting. Signals were computed for the 8 waveforms (LTE and STE waveforms in **Figure 1** were padded to match TDE duration), scaled to 10 b-values (from 0 to 4.5 $ms/µm^2$), each with 40 rotations: a Fibonacci-sphere set calculated with DIPY v1.12.1 [36] for LTE, and the ESR set found in https://github.com/Neurophysics-CFIN/GFO [28,29] for STE/TDE. The signal of each compartment was also recorded separately. Each simulation was repeated with 5 seeds to estimate variability across runs.

## 3.3 | Specimens

All experimental methods described were performed in accordance with the guidelines of the Canadian Council on Animal Care policy on the care and use of experimental animals and an ethics protocol approved by the Animal Care Committee of Western University.

Four C57Bl/6 mice (2 males, 2 females) were anesthetized by induction with 4% isoflurane in oxygen and were positioned supine and secured to a Styrofoam surface within a fume hood, with anesthesia maintained using a continuous isoflurane/oxygen supply using a nose cone. Transcardiac perfusion and subsequent brain dissection were performed similar to [37]. Brains dissected from the skull were post-fixed overnight in 4% PFA at 4°C before transfer to 0.01% sodium azide in 1× PBS for long-term storage at 4°C.

## 3.4 | *Ex Vivo* Data Acquisition and Preprocessing

*Ex vivo* data was acquired on a 15.2 T Bruker scanner located at the Centre for Functional and Metabolic Mapping (CFMM) with 1 T/m gradient strength using 3D multi-shot EPI with double sampling and parameters: 200 x 200 x 250 $µm^3$ resolution, TE/TR = 63.75/375 ms, partial Fourier = 6/8, 2 segments, 4 repetitions. All gradient waveforms were acquired with b-value shells of 2.25 and 4.5 $ms/µm^2$ with 40 rotations each, along with 20 b=0 volumes for the protocol. Data from different waveforms and b-values were interspersed throughout the acquisition to mitigate duty cycle. LTE rotations were derived via electrostatic repulsion optimization over a sphere [28,38].

STE rotations were derived via SO(3) optimization using quaternions to ensure uniform sampling of each gradient axis [28]. The total scan time for each specimen was 14 hours.

Data was preprocessed using the DESIGNER (v2.0.04) pipeline [39], including MP-PCA denoising [40–43] with Rician bias correction [44], Gibbs ringing correction for partial Fourier acquisitions [45,46], and eddy current distortion correction [47,48].

## 3.5 | Data Analysis

### *Simulations*

Powder-averaged signals from the STEs were fit to Eq. 1 to compute diffusivity and variance while including $Ob^3$ to reduce bias from higher order effects. The TDEs were used to compute $D(\omega)$ and $V_{iso}(\omega)$. To examine the form of diffusivity/variance dispersion with frequency, we computed the normalized numerical second derivative of $D(\omega)$ and $V_{iso}(\omega)$, $d_2$, where $d_2 > 0$ indicates convexity while $d_2 < 0$ indicates concavity. Powder-averaged (across waveform rotations) signals from the individual compartments from the TDE set were used to calculate the ground-truth $D^c(\omega)$ and covariance terms for $V_{iso,cd}$ in Eq. 11. Finally, we fit a diffusional kurtosis tensor (DIPY v1.12.1 [36]) to the individual compartment signals for the LTE set to calculate ground-truth $\Delta D^c(\omega)$ required for $V_{RV}$ in Eq 12.

### *Ex Vivo Data*

Powder-averaged signal from the waveforms in **Figure 1** were fit to Eq. 1 to compute diffusivity and variance (excluding $\mathcal{O}b^3$ term). The normalized numerical second derivative was used to assess the convexity of $D(\omega)$ across regions. μFA was computed for both SA and SI STEs using the frequency-matched 48 Hz LTE data via Eq. 18.

Regions of interest (ROIs) including the global white matter, fornix (Fnx), optic tract (OT), corticospinal tract (CST), cerebellar gray matter (Cb), hippocampus (HC), and the cortex (CX) were extracted from the Allen Mouse Brain Atlas [49]. The Atlas was registered to the mean b=0 volume from each specimen using affine and symmetric diffeomorphic transformations using ANTs v2.6.5 [50]. Outputted transformations were used to bring ROIs from the Atlas space into the dMRI space for each specimen. To mitigate partial volume effects in white matter regions, voxels with μFA (derived from the SI STE) < 0.4 were excluded prior to computing metric values in each region.

## 3.6 | Statistical Analysis

Paired sample t-tests were used to examine differences in diffusivity, diffusional variance, kurtosis, and µFA between SI and SA STEs in examined ROIs. A Bonferroni correction was used to control for multiple comparisons when examining differences across multiple ROIs. All statistical analyses were performed in MATLAB version R2024b (MathWorks Inc.).

# 4 | Results

## 4.1 | Simulations

We first performed simulations in various substrates (**Figure S2**) to examine how the convexity of $D(\omega)$ impacts the difference in STE diffusivity due to SA (**Figure 2**). Overall, simulated $D_{SA}$ – $D_{SI}$ matches theoretical predictions (Eq. 13) very well. When $D(\omega)$ is linear (Cyl. γ [0.5, 4.4] μm), there is the smallest diffusivity difference between STEs (with slight positive bias likely due to slightly higher average frequency in the SA compared to the SI STE). Conversely, in the other five substrates, when $D(\omega)$ is concave ($d_2 < 0$), there is a negative diffusivity bias whereas if $D(\omega)$ is convex ($d_2 > 0$) there is a positive diffusivity bias.

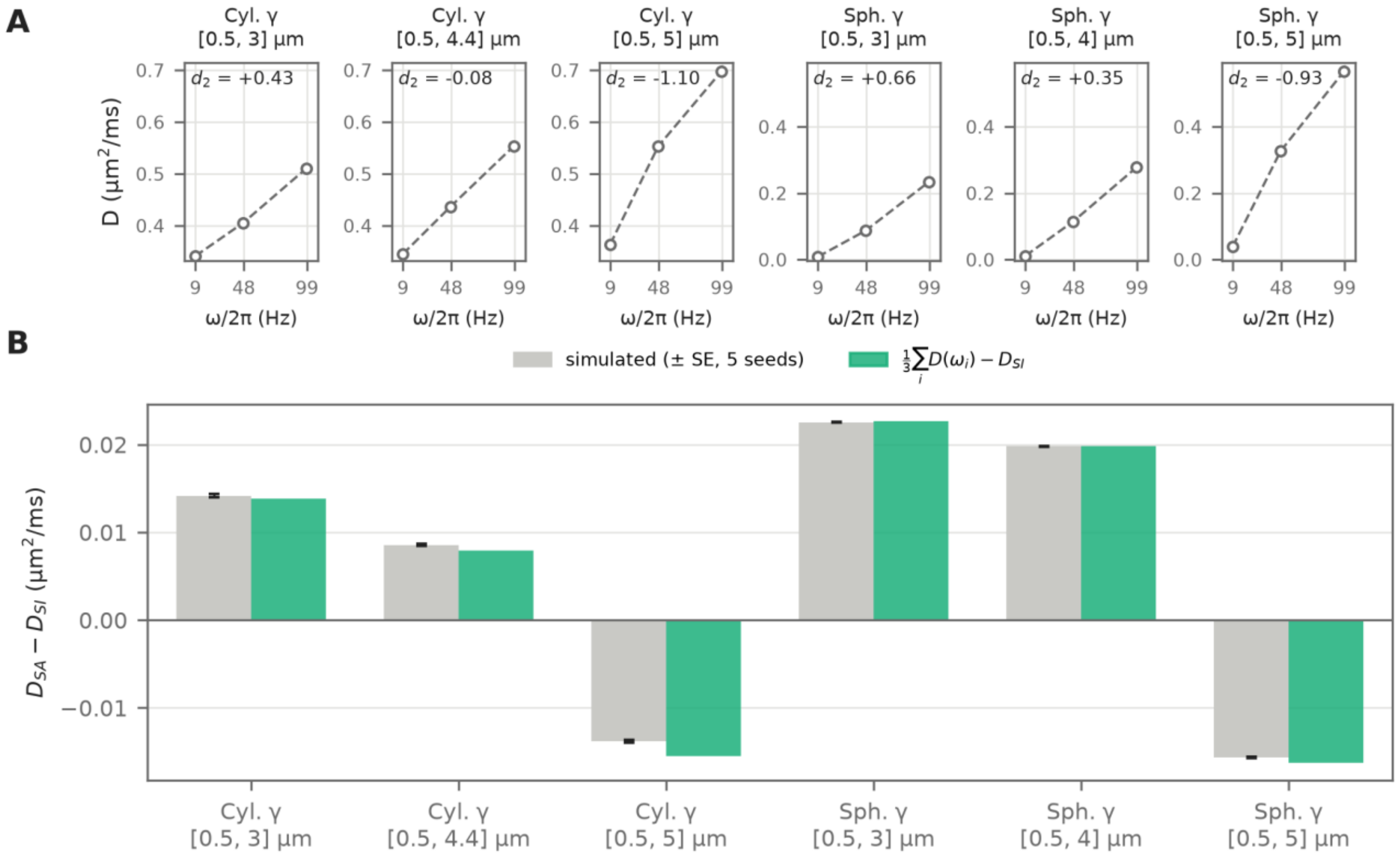

***Figure 2. Diffusivity bias due to spectral anisotropy in simulations.*** *A – Plots of $D(\omega)$ from each simulation substrate, with the normalized second derivative shown as text at the top of each plot ($d_2 > 0$ indicates convex while $d_2 < 0$ indicates concave $D(\omega)$). B – Simulated diffusivity difference between SA and SI STEs (grey) along with theoretical diffusivity bias computed via Eq. 13 (green).*

Using these same substrates, we examined whether theoretical predictions matched simulation results for diffusional variance bias (**Figure 3**). Similar to the diffusivity bias, when $V_{iso}(\omega)$ is concave ($d_2 < 0$), this causes a negative $V_{iso,\omega} - V_{iso}(\omega_{SI})$ bias due to SA, while convex ($d_2 > 0$) $V_{iso}(\omega)$ produces a positive bias. As expected, the covariance deficit relative to perfect spectrally isotropic encoding ($V_{iso,cd}$), produces a negative variance bias in all substrates. $V_{iso,cd}$ generally had a similar magnitude to $V_{iso,\omega} - V_{iso}(\omega_{SI})$. $V_{RV}$ produces a positive bias only in cylinders as expected, although with smaller magnitude relative to the other terms. Interestingly, $V_{RV}$ increases in magnitude with inclusion of larger radii cylinders, which we also show in **Figure S3** via simulations with uniform radii at increasing radii (where $V_{RV}$ is the only source of variance difference between STEs under the Gaussian phase approximation). Overall, the sum of these terms (Eq. 15) matches the simulated difference between STEs well, with some small divergence found when including larger spheres ([0.5, 5] μm).

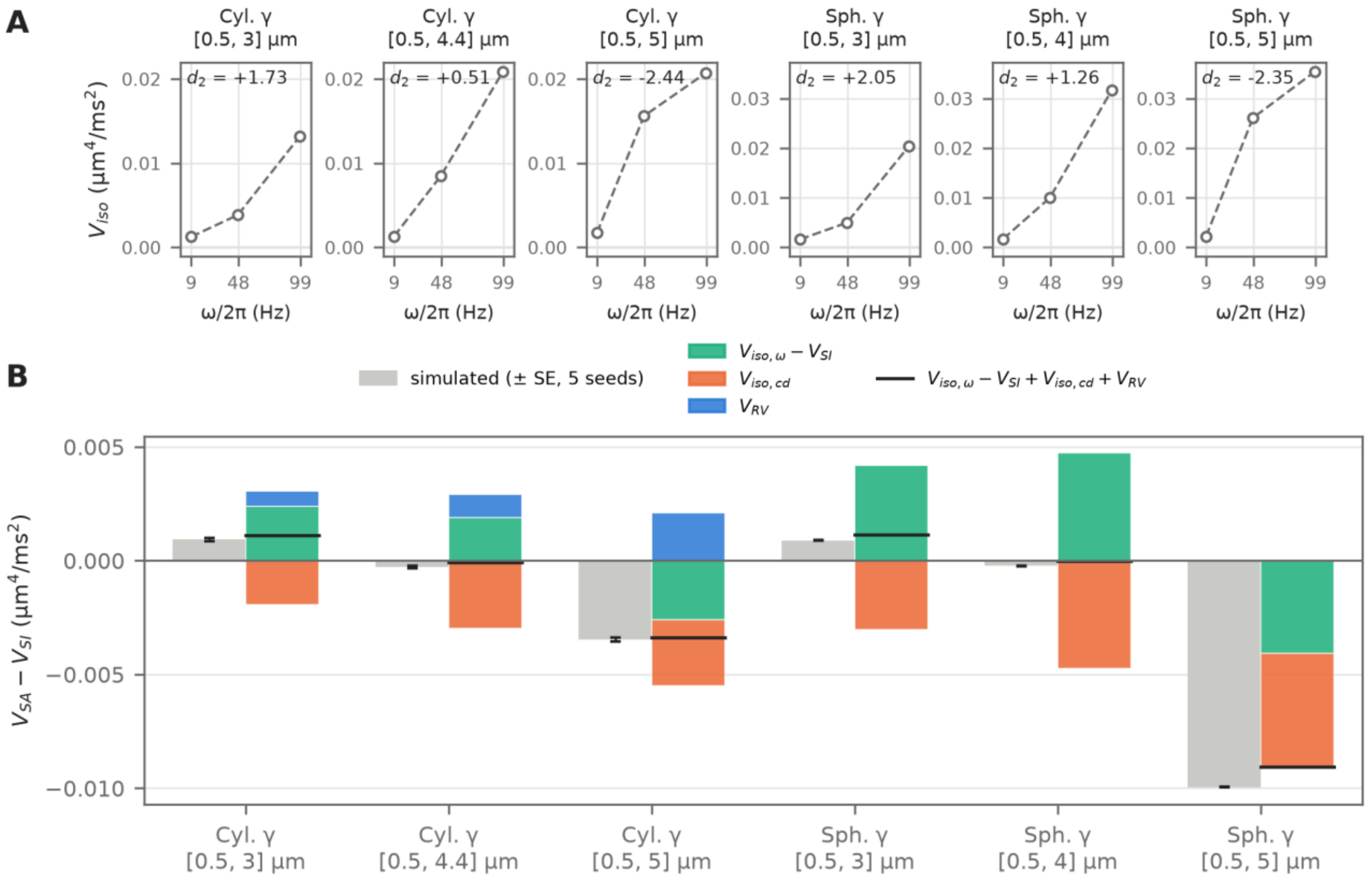

***Figure 3. Diffusional variance bias due to spectral anisotropy in simulations.*** *A – Plots of* $V_{iso}(\omega)$ *from each simulation substrate, with the normalized second derivative shown as text at the top of each plot (*$d_2$

*> 0 indicates convex while $d_2$ < 0 indicates concave $D(\omega)$). B – Simulated variance difference between SA and SI STEs along with predicted theoretical variance bias with each component separated as in Eq. 15.*

## 4.2 | Ex Vivo Data

**Figure 4** shows signal decay plots across ROIs and diffusivity and diffusional variance maps from each waveform shape in a representative specimen. For LTE, increasing frequency yields greater signal attenuation with higher diffusivity and variance. SI and SA STE have qualitatively similar maps and signal attenuation, with the SA STE having slightly less signal attenuation, particularly in white matter regions.

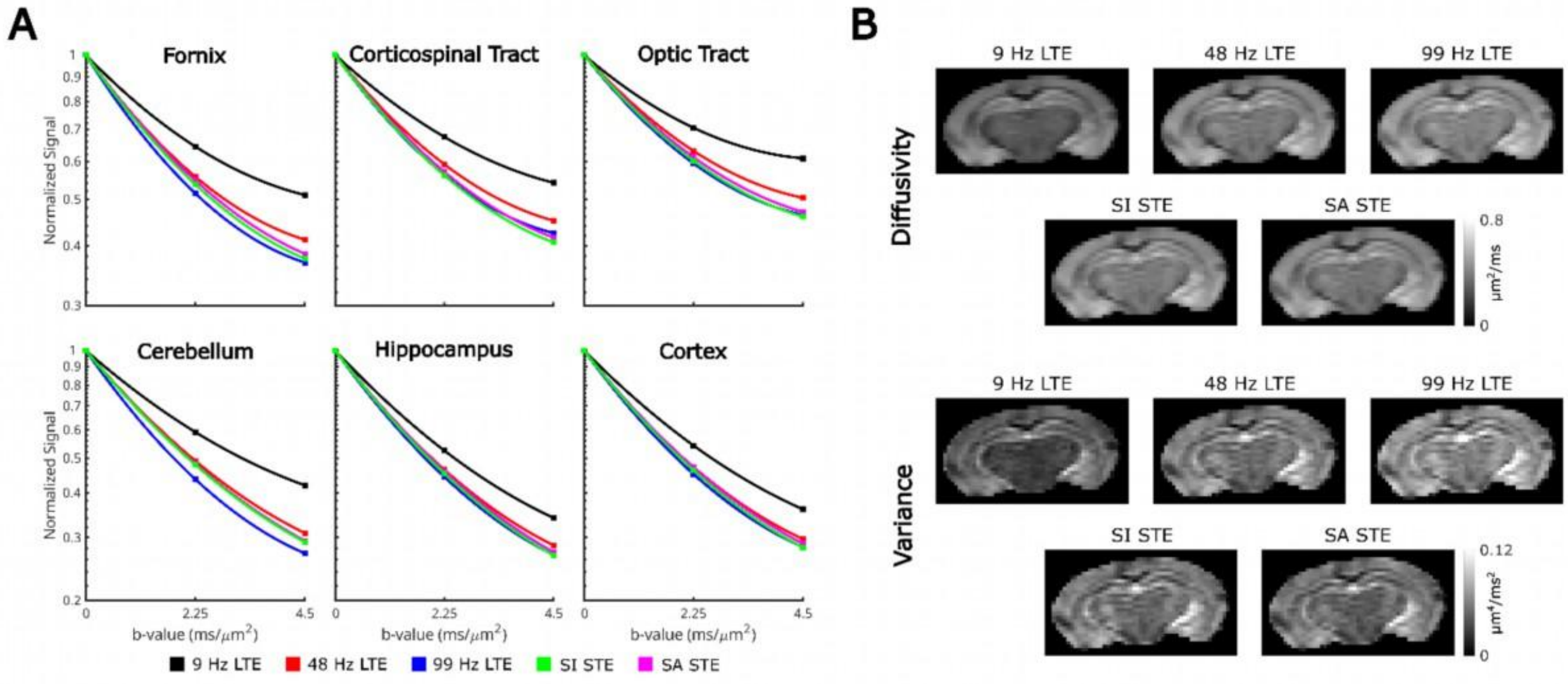

***Figure 4. Signal decay plots and diffusivity and variance maps from a representative specimen.*** *A - Normalized signal decay plot for each waveform shape across 6 regions-of-interest. B - Fitted diffusivity and variance maps from the same specimen for each waveform shape.*

Exploration of diffusivity bias due to SA in our *ex vivo* data is shown in **Figure 5**. The normalized second derivative of $D(\omega)$ derived from the LTEs showed a concave relationship across all ROIs, consistent with past literature [32,33], with $d_2$ ranging from -1.244 to -2.608. As expected from theory and simulations, we found a significantly lower diffusivity from the SA compared to the SI STE in all ROIs. The cerebellum had smaller $d_2$ (closer to linear) than all other ROIs and had the smallest diffusivity difference between the STEs ($D_{SA}$-$D_{SI}$ = -0.005 compared to < -0.01 $\mu m^2/ms$ in all other ROIs), consistent with theory.

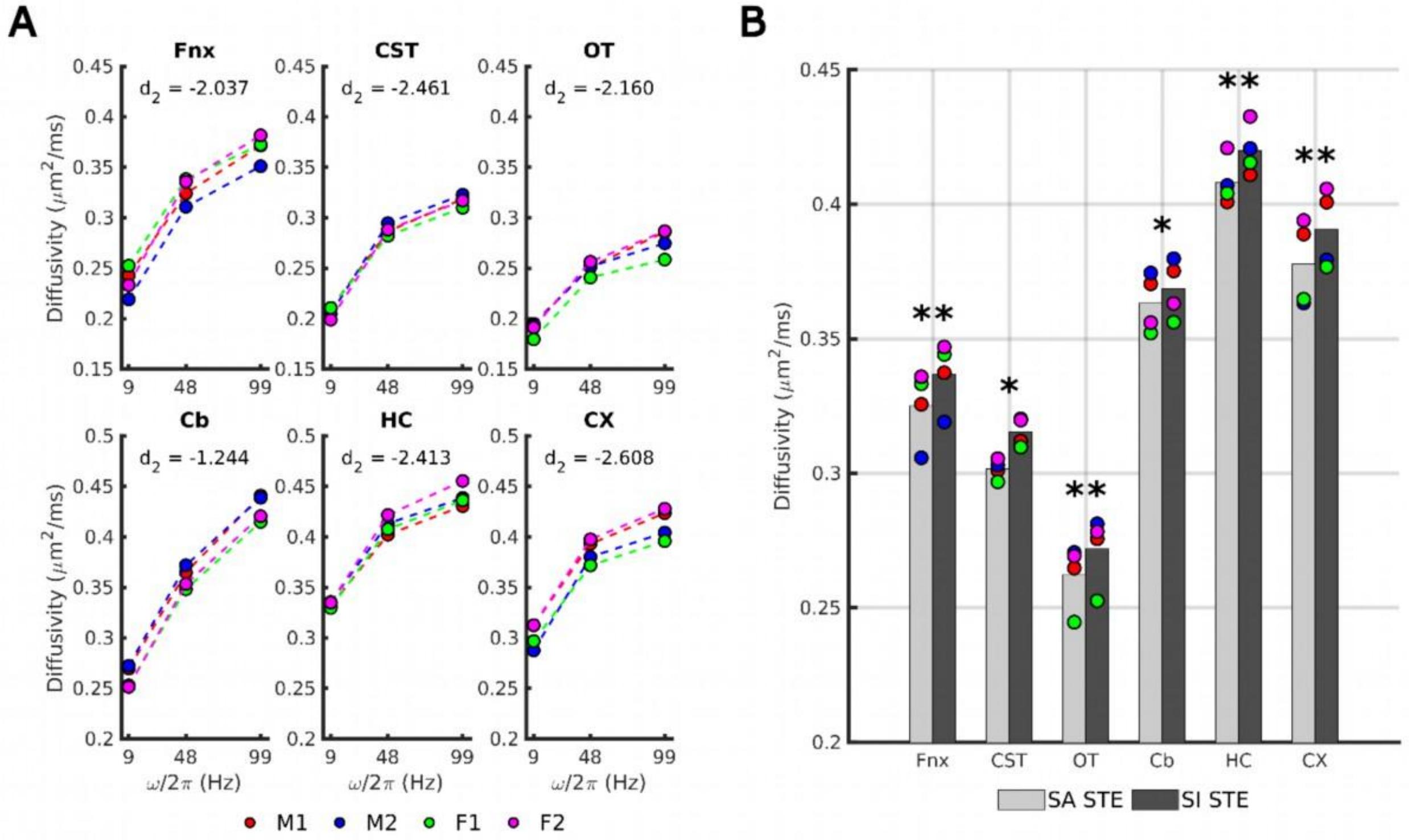

***Figure 5. Ex vivo data showing the effect of spectral anisotropy on diffusivity.*** *A - Frequency-dependent diffusivity curves for each subject and ROI shown for each specimen (M1, M2, F1, F2). Mean normalized second derivative of* $D(\omega)$*,* $d_2$*, shown as text in each plot. B - Diffusivity values from SA and SI STE waveforms across ROIs, with individual specimen values overlaid and group means shown as bars. Differences between SA and SI STE diffusivity assessed via a paired t-test corrected for multiple comparisons,* $*p<0.05$*,* $**p<0.01$*. Fnx = fornix, CST = corticospinal tract, OT = optic tract, Cb = cerebellar gray matter, HC = hippocampus, CX = cortex.*

**Figure 6** shows *ex vivo* data illustrating the effect of SA on diffusional variance, kurtosis, and µFA in global white matter. $V_{LTE}$ shows a positive concave relationship with frequency. The observed difference in variance from the STEs was -0.003 $\mu m^4/ms^2$. The negative bias suggests that the observed negative bias must be primarily due to concave $V_{iso}$ frequency dependence and/or inter-axis covariance deficit relative to perfect spectrally isotropic encoding, since $V_{RV}$ is strictly positive. Interestingly, despite a negative variance bias due to SA ($p<0.01$), kurtosis exhibits a positive bias ($p<0.01$) which is driven by the negative bias in diffusivity ($p<0.001$). This positive kurtosis bias leads to a reduction in µFA computed via the SA compared to the SI STE ($p<0.01$).

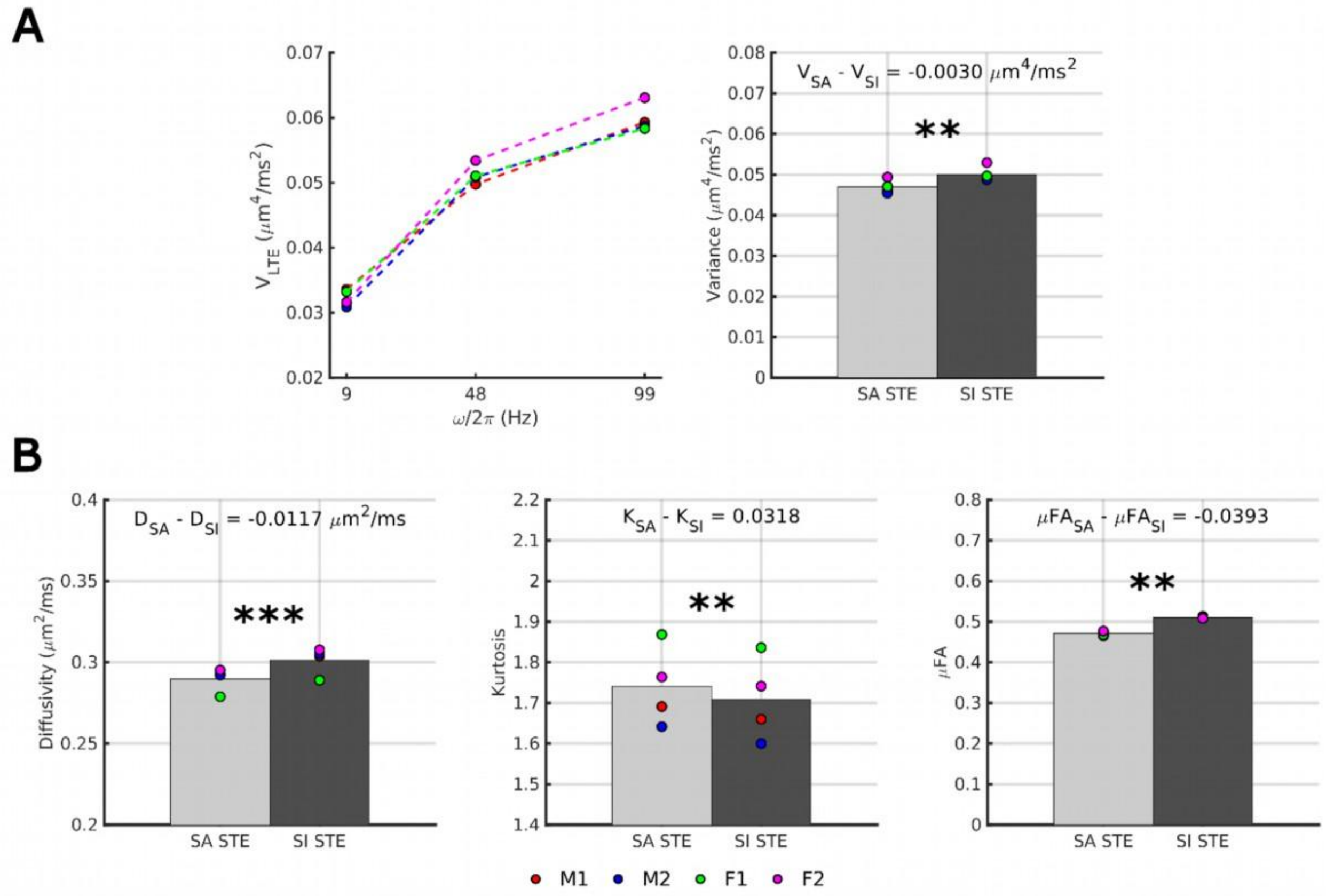

***Figure 6. Effects of spectral anisotropy on diffusional variance, kurtosis, and µFA in global white matter.*** *A – Variance from LTEs across frequencies and experimental difference V from SA and SI STEs. B – Difference in diffusivity, kurtosis, and µFA from SA and SI STEs. Plots comparing SA and SI STEs show individual specimen values (M1, M2, F1, F2) overlaid and group means shown as bars. Differences in diffusional variance, diffusivity, kurtosis, and µFA between STEs assessed via a paired t-test,* *$p<0.05$, **$p<0.01$, ***$p<0.001$.

Finally, we examined if we could detect variance biases across different brain regions, which is shown in **Figure 7**. Variance shows a significant negative bias due to SA across all ROIs except the cerebellar grey matter. Kurtosis shows trends of positive SA bias particularly in white matter regions, although not significant. Similarly, µFA shows trends of negative bias due to SA particularly in white matter regions.

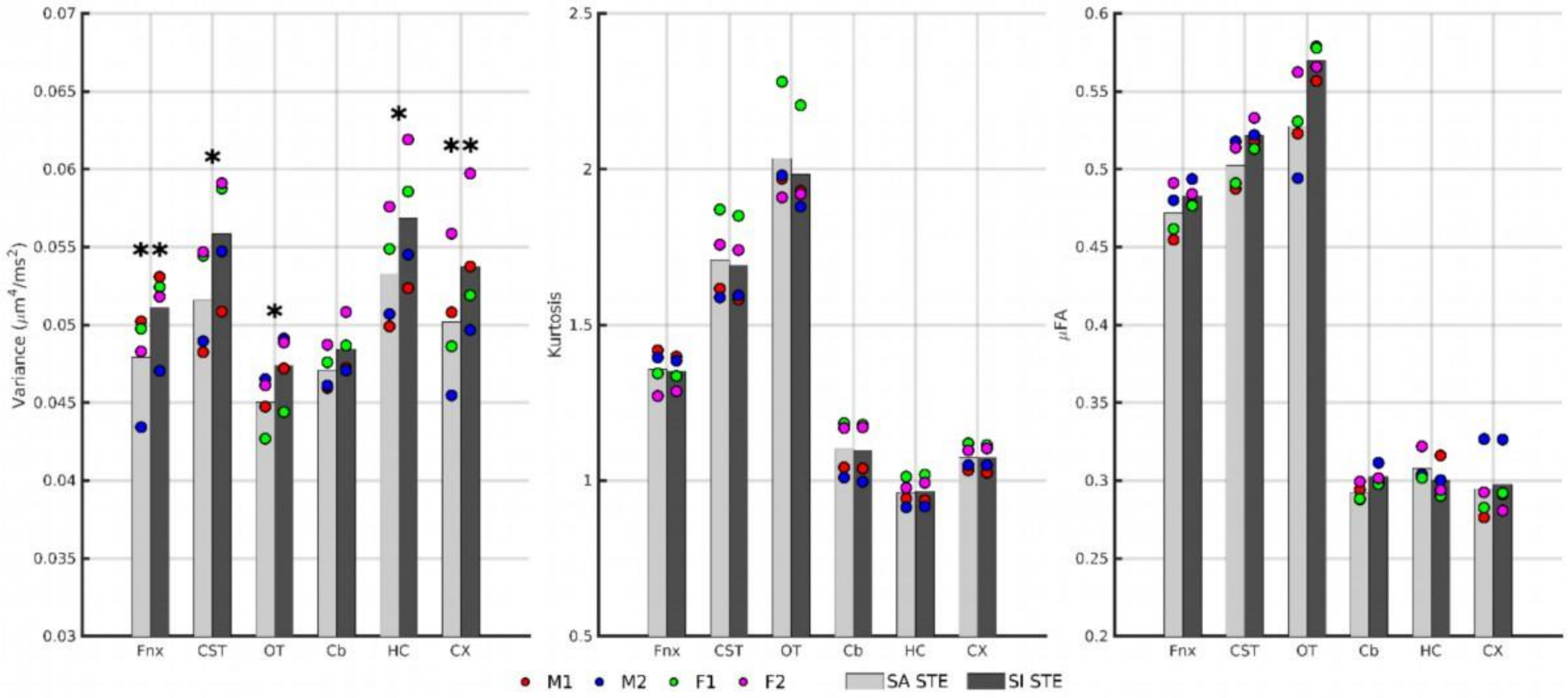

***Figure 7. Effects of spectral anisotropy on variance, kurtosis, and μFA in various ROIs.*** *Plots show individual spcimen values (M1, M2, F1, F2) overlaid and group means shown as bars. Differences in variance, kurtosis, and μFA between STEs assessed via a paired t-test, *$p<0.05$, **$p<0.01$. Fnx = fornix, CST = corticospinal tract, OT = optic tract, Cb = cerebellar gray matter, HC = hippocampus, CX = cortex.*

# 5 | Discussion and Conclusions

In this work we investigated the effects of spectral anisotropy in b-tensor diffusion encoding by combining theory, simulations, and *ex vivo* experiments using spectrally isotropic and anisotropic STE waveforms. First, we presented theory showing how SA can affect diffusivity and diffusional variance estimates based on frequency-dependent diffusion. We then use simulations to show these predictions are accurate in idealized conditions and finally show that we can reliably detect these effects using experimental *ex vivo* data. We also show that SA can cause bias in diffusional kurtosis and microscopic anisotropy estimates.

The theory presented shows that the presence and magnitude of diffusivity bias due to SA depends on how diffusivity varies with frequency. If $D(\omega)$ is linear there is no bias due to SA; otherwise, bias due to SA depends on the convexity of $D(\omega)$: concave produces a negative diffusivity bias while convex produces a positive bias. Our simulations in **Figure 2** confirm this: convex $D(\omega)$ observed for cylinders and spheres with radii [0.5, 3] µm produced positive bias while concave $D(\omega)$ observed with inclusion of larger radii’s ([0.5, 5] µm) produced negative bias between STEs. We also show that the diffusivity difference can be estimated by measuring the diffusivity from each STE axis-specific frequency (via Eq. 13) which matches well with observed differences. Our *ex vivo* data show these same effects, with concave $D(\omega)$ and lower diffusivity from the SA compared to the SI STE in all ROIs (**Figure 5**). The observed concave $D(\omega)$ matches well with the $\omega^{0.5}$ dependence observed throughout the brain [32,33] due to 1D structural disorder [51].

We also show that SA can produce bias in diffusional variance estimates that depends on three terms (Eq. 15,16). One term is variance that comes from diffusivity variance across rotations of the waveform ($V_{RV}$). This term is sensitive to anisotropic frequency dependence as it depends on different rates of change of $D_{\parallel}$ and $D_{\perp}$ with frequency (Eq. 12), which has been identified previously [23,27,52]. Our simulations show that in cylinders there is measurable $V_{RV}$, where the measured $V_{RV}$ increases with the inclusion of larger radii’s (**Figure 3**). This is also evident in **Figure S3**, where $V_{RV}$ is negligible with cylinder radii below 2 µm and has larger values with increasing radii. While when $V_{RV}$ becomes a significant factor will depend on the waveform frequency relative to cell size and intrinsic diffusivity, these results suggest that in the mouse brain with axon radii typically <1 µm [53,54], the effect of $V_{RV}$ is likely negligible. Agreeing with this, the experimentally observed *negative* variance difference of -0.003 $\mu m^4/ms^2$ suggests $V_{RV}$ was not large enough to overcome other negative sources of bias.

The other factors that can impact diffusional variance due to SA are (1) the convexity of $V_{iso}(\omega)$, $V_{iso,\omega} - V_{iso}(\omega_{SI})$, and (2) the covariance deficit of the SA STE relative to spectrally isotropic encoding, $V_{iso,cd}$ (Eq. 15,16). From our simulations, we show that as expected when $V_{iso}(\omega)$ is concave this produces a negative bias in $V_{iso,\omega} - V_{iso}(\omega_{SI})$ while a positive bias is seen when $V_{iso}(\omega)$ is convex. The covariance deficit term is strictly negative as seen in **Figure 3** and can be similar or larger in magnitude compared to the other two terms. From our *ex vivo* data, we show that in global white matter SA produces a negative bias in diffusional variance (**Figure 6**). While we could not disentangle all terms in Eq. 16 with our experimental data, this shows that concave $V_{iso}(\omega)$ and/or $V_{iso,cd}$ are causing the observed variance difference between the STEs. This was also consistent across smaller ROIs (**Figure 7**), where negative variance bias due to SA was evident across all ROIs and specimens. An additional factor that could cause differences due to SA is intra-compartmental or microscopic diffusional variance [52,55,56]. **Figure S3** shows evidence of microscopic diffusional variance (which is absorbed by $V_{iso}$) as cylinders with uniform radii should have zero variance in compartmental diffusivities so long as the Gaussian phase approximation is valid.

From the effects of SA on diffusivity and diffusional variance, we show differences in kurtosis and microscopic anisotropy derived from both STEs. Experimentally, we show a positive kurtosis bias in white matter due to SA which is driven by the negative diffusivity bias, which consequently leads to reduced µFA estimates (**Figure 6**). These trends are also consistent in smaller ROIs; however, no significant differences were found (**Figure 7**).

While we showed measurable differences in diffusivity, variance, kurtosis, and µFA due to SA, they were relatively small (D: -3.88%, V: -6.09%, K: 1.86%, µFA: -7.70% in global white matter). However, we purposely designed this experiment to maximize SA with frequency centroids ranging 9-99 Hz in the SA STE. A recent study examining spectral tuning on a preclinical scanner reported STE frequency centroids ranging 21-69 Hz [21], while clinical STE waveforms often exhibit smaller ranges, for example 3-14 Hz [57]. As the SA in these waveforms is much smaller than those investigated in the current study and the frequency dispersion of dMRI metrics is also smaller *in vivo* than *ex vivo* [58], the effect of SA is expected to be much smaller in clinical data.

Therefore, STE SA is unlikely to significantly bias dMRI parameters in most scenarios so long as the spectral trace is matched between waveforms. However, this may not be true for pathology where cellular sizes become larger compared to diffusion distances, as the simulations showed that bias increased with cellular size. It should also be noted that STE SA may have larger impacts when STEs are not rotated sufficiently to ensure uniform sampling of each gradient axis. We ensured uniform sampling by using rotation schemes utilizing Euler angles [28], however, this relatively new approach may not yet be common practice.

While this work focused on the potential for measurement bias when using traditional b-tensor fitting techniques, the formalism presented here for SA STE presents opportunities for new sources of diffusion contrast. For example, if multi-frequency SI STE measurements are made along with SA STE, the individual terms of Eq. 16 could possibly be experimentally estimated. While we did not experimentally perform multi-frequency SI STE here because of the large TE increases it would have necessitated, this is an avenue for future exploration. However, given the small differences between SA and SI STEs we observed here, accurate measurement of these contrasts in brain tissue would likely be challenging.

Similar to existing b-tensor dMRI theory, we have ignored intra-compartmental diffusional kurtosis. However, the $\omega^{0.5}$ frequency dependence measured experimentally suggests that frequency dependent intra-compartmental kurtosis is also present [59]. As shown in **Figure S3**, when ignoring intra-compartmental kurtosis, this intra-compartmental source of “apparent diffusional variance” is absorbed into $V_{iso}$. On the other hand, our simulations also show that voxel-level frequency-dependent variance (which leads to frequency dependent kurtosis) can arise from compartments having different diffusivity frequency dependence, even in the absence of intra-compartmental kurtosis, which to our knowledge has so far been ignored in the literature. Accordingly, future work disentangling the effects of intra-compartmental kurtosis, inter-compartmental diffusional variance, and their dependencies on frequency, are needed.

This study has several limitations. Firstly, while our SI STE has near-identical frequency centroids across encoding axes, the frequency spectra differ. Future work could implement sequential STE designs which ensure matched frequency spectra across encoding axes [26]. Secondly, our theory assumed unrealistic delta-function $Q(\omega)$. However, we observed good agreement with theory in the simulations despite this approximation. Additionally, the SA and SI STEs have slightly different average frequency content (52 vs. 48 Hz), which may introduce slight biases between them not due to SA. For example, the non-zero diffusivity bias in cylinders [0.5, 4.4] µm (**Figure 2**) is primarily due to these differences. Finally, the data presented was *ex vivo* only using a high-performance gradient system (1 T/m gradient strength). *In vivo* acquisitions particularly in humans would be challenged by the long gradient durations required for these STEs, although high-performance systems are becoming more available [60,61] which could make investigations such as these more feasible.

In conclusion, this study demonstrates that spectral anisotropy in spherical tensor encoding can systematically bias dMRI metrics due to frequency-dependent diffusion independently of the average spectral content. By combining theory, simulations, and *ex vivo* experiments, we show that SA alters both diffusivity and diffusional variance, with the direction and magnitude of these effects primarily determined by the functional form of diffusivity and isotropic variance frequency-dependence, respectively.

# 6 | Appendix

## S1 | 2-dimensional geometry

### S1.1 | Planar Tensor Encoding Diffusivity

We consider a spectrally anisotropic planar tensor encoding (PTE) waveform in a 2D geometry, with two different encoding frequencies $\omega_{G1}$ and $\omega_{G2}$. We consider a 2D diffusion tensor where the frequency-dependent parallel and perpendicular diffusivities can be defined as:

$$D_{\parallel}(\omega) = D_{0,\parallel} + \rho_{\parallel}(\omega) \tag{S1}$$

and

$$D_{\perp}(\omega) = D_{0,\perp} + \rho_{\perp}(\omega) \tag{S2}$$

where $D_0$ is the diffusivity at 0 Hz and $\rho(\omega)$ is the frequency-dependent component. We assume there is no isotropic variance (i.e., $\tilde{V}_{iso} = 0$).

The projection of the diffusivity along any angle $\phi$ relative to the diffusion tensor’s principal axis can be expressed in terms of the parallel and perpendicular diffusivities:

$$D(\omega, \phi) = D_{\perp}(\omega) + \Delta D(\omega)cos^2(\phi) \tag{S3}$$

where $\Delta D(\omega) = D_{\parallel}(\omega) - D_{\perp}(\omega)$.

The measured diffusivity for a general PTE will be the average of the diffusivities along each of the two principal directions of the waveform:

$$D_{PTE}(\phi) = \frac{\left(D_{\perp}(\omega_{G1}) + \Delta D(\omega_{G1})cos^2(\phi)\right) + \left(D_{\perp}(\omega_{G2}) + \Delta D(\omega_{G2})sin^2(\phi)\right)}{2} \tag{S4}$$

This can be simplified using $sin^2(\phi) = 1 - cos^2(\phi)$ to:

$$D_{PTE}(\phi) = \frac{\left(D_{\perp}(\omega_{G1}) + D_{\perp}(\omega_{G2}) + \Delta D(\omega_{G2})\right) + \left((\Delta D(\omega_{G1}) - \Delta D(\omega_{G2}))cos^2(\phi)\right)}{2} \tag{S5}$$

### S1.2 | Powder-Averaged Diffusivity

Upon 2D rotations of the waveform from 0 to π, $\langle cos^2(\phi) \rangle = 1/2$, Eq. S5 can be simplified to the unsurprising result:

$$\langle D_{PTE} \rangle = \frac{D(\omega_{G1}) + D(\omega_{G2})}{2} \tag{S6}$$

where $D(\omega) = (D_{\parallel}(\omega) + D_{\perp}(\omega))/2$.

### S1.3 | Diffusivity Variance with Rotation

Next, we want to examine how spectral anisotropy can introduce diffusional variance due to variance in diffusivity estimates with waveform rotation. We can define the variance in diffusivity with rotation to be:

$$Var[D_{PTE}] = \langle {D_{PTE}}^2 \rangle - \langle D_{PTE} \rangle^2 \tag{S7}$$

From Eq. S5, we can write:

$$\langle D_{PTE} \rangle^2 = \left( \frac{\left( D_{\perp}(\omega_{G1}) + D_{\perp}(\omega_{G2}) + \Delta D(\omega_{G2}) \right) + \frac{1}{2} \left( (\Delta D(\omega_{G1}) - \Delta D(\omega_{G2}) \right)}{2} \right)^2 \tag{S8}$$

and:

$${D_{PTE}}^2 = \left( \frac{\left( D_{\perp}(\omega_{G1}) + D_{\perp}(\omega_{G2}) + \Delta D(\omega_{G2}) \right) + \left( (\Delta D(\omega_{G1}) - \Delta D(\omega_{G2})) cos^2(\phi) \right)}{2} \right)^2 \tag{S9}$$

With some algebraic manipulation using $\langle cos^2(\phi) \rangle = 1/2$ and $\langle cos^4(\phi) \rangle = 3/8$, we can express the diffusional variance as:

$$Var[D_{PTE}] = \frac{1}{32} \left( \Delta D(\omega_{G1}) - \Delta D(\omega_{G2}) \right)^2 \tag{S10}$$

## S2 | 3-dimensional geometry

### S2.1 | Spherical Tensor Encoding Diffusivity

For this case we will similarly consider an STE that has different frequency content across encoding axes ($\omega_{G1}, \omega_{G2}, \omega_{G3}$). We consider an axially symmetric diffusion tensor which we will rotate uniformly over a sphere relative to the STE frame. We also assume there is no isotropic variance (i.e., $\tilde{V}_{iso} = 0$).

Similar to the 2D case, the diffusivity along an arbitrary direction is:

$$D(\omega, \theta) = D_{\perp}(\omega) + \Delta D(\omega) \cos^2(\theta) \tag{S11}$$

where $\theta$ is the angle between the parallel axis of diffusivity and the direction being probed. Considering an STE waveform with $u_i$ in three orthogonal directions:

$$D_{STE}(\boldsymbol{u}) = \frac{1}{3} \sum_{i=1}^{3} D_{\perp}(\omega_i) + \Delta D(\omega_i) {u_i}^2 \tag{S12}$$

where $u_i = \cos \theta_i$ is the direction cosine for axis $i$ and $\omega_i$ is the frequency for axis $i$. Because the three axes are orthogonal,

$$\sum_{i=1}^{3} u_i^2 = 1 \tag{S13}$$

## S2.2 | Powder-Averaged Diffusivity

Over a sphere, the average squared direction cosine for any particular axis is $\langle u_i^2 \rangle = 1/3$. Accordingly, we find that over all rotations of the diffusion tensor relative to the STE waveform (with each rotation having a unique set of direction cosines $\boldsymbol{u}$):

$$\langle D_{STE} \rangle = \frac{1}{3} \sum_{i=1}^{3} D_{\perp}(\omega_i) + \frac{1}{3} \Delta D(\omega_i) \tag{S14}$$

Notably, the expectation operation only applied to $u_i$ and not $\omega_i$ because the frequencies remain constant for all rotations of the diffusion tensor, and only $\boldsymbol{u}$ changes. Substituting $D(\omega_i) = \frac{\left(D_{\parallel}(\omega_i) + 2D_{\perp}(\omega_i)\right)}{3} = D_{\perp}(\omega_i) + \frac{1}{3} \Delta D(\omega_i)$ yields a result analogous to the 2D case, where the diffusivity is the average diffusivity across the three sampled frequencies:

$$\langle D_{STE} \rangle = \frac{1}{3} \sum_{i=1}^{3} D(\omega_i) \tag{S15}$$

## S2.3 | Diffusivity Variance with Rotation

The variance in diffusivity is given by:

$$Var[D_{STE}] = \langle (D_{STE}(\boldsymbol{u}) - \langle D_{STE} \rangle)^2 \rangle \tag{S16}$$

The first step is to find $D_{STE}(\boldsymbol{u}) - \langle D_{STE} \rangle$ from Eq. S12 and S14:

$$D_{STE}(\boldsymbol{u}) - \langle D_{STE} \rangle = \frac{1}{3}\sum_{i=1}^{3} \Delta D(\omega_i){u_i}^2 - \frac{1}{3}\Delta D(\omega_i) \tag{S17}$$

Taking the square:

$$\begin{gathered} (D_{STE}(\boldsymbol{u}) - \langle D_{STE} \rangle)^2 = \frac{1}{9}\sum_{i=1}^{3} \Delta D(\omega_i)^2 \left({u_i}^4 - \frac{2}{3}u_i^2 + \frac{1}{9}\right) + \\ \frac{1}{9}\sum_{i<j} 2\Delta D(\omega_i)\Delta D(\omega_j)\left(u_i^2 u_j^2 - \frac{1}{3}u_i^2 - \frac{1}{3}u_j^2 + \frac{1}{9}\right) \end{gathered} \tag{S18}$$

Similar to above, $\langle u_i^2 \rangle = 1/3$. Also, it can be shown that $\langle u_i^4 \rangle = 1/5$ and $\langle u_i^2 u_j^2 \rangle = 1/15$. Note that orthogonality (Eq. S13) is implicit in the result for $\langle u_i^2 u_j^2 \rangle$. After these substitutions:

$$Var[D_{STE}] = \langle (D_{STE}(\boldsymbol{u}) - \langle D_{STE} \rangle)^2 \rangle = \frac{4}{405}\left[\sum_{i=1}^{3} \Delta D(\omega_i)^2 - \sum_{i<j} \Delta D(\omega_i)\Delta D(\omega_j)\right] \tag{S19}$$

With some algebraic manipulation, we arrive at an expression analogous to the 2D case:

$$Var[D_{STE}] = \frac{2}{405}\sum_{i<j} \left(\Delta D(\omega_i) - \Delta D(\omega_j)\right)^2 \tag{S20}$$

## Data and Code Availability

The *ex vivo* MRI data acquired for this study are publicly available at https://doi.org/10.5683/SP4/D1KJYU. The code used to generate the diffusion gradient waveforms is available on GitHub at https://github.com/baron-lab/dmri-shapegen. The diffusion pulse sequence incorporating Euler Angle rotations implemented for this study is available upon request to the corresponding author.

## Funding

This research was supported by the Natural Sciences and Engineering Research Council of Canada: Canada Graduate Scholarships—Doctoral Program (NSERC-CGSD), NSERC Discovery RTI-2023-00108, Canada Research Chairs (950-231993), and Canadian Institutes of Health Research Project Grants (No. 541294).

## Acknowledgments

Anthropic Claude was used to assist in developing code for the simulations (random walks themselves were performed by Disimpy, but setting up runs for all the different substrates and waveforms was done with AI assistance), figure formatting, and to verify accuracy of mathematical derivations. Microsoft Copilot (GPT-5) was used to assist with editing portions of the manuscript. The authors verified all content generated with AI assistance and take full responsibility for the accuracy and integrity of the manuscript.

# 7 | References

# 8 | Supporting Information

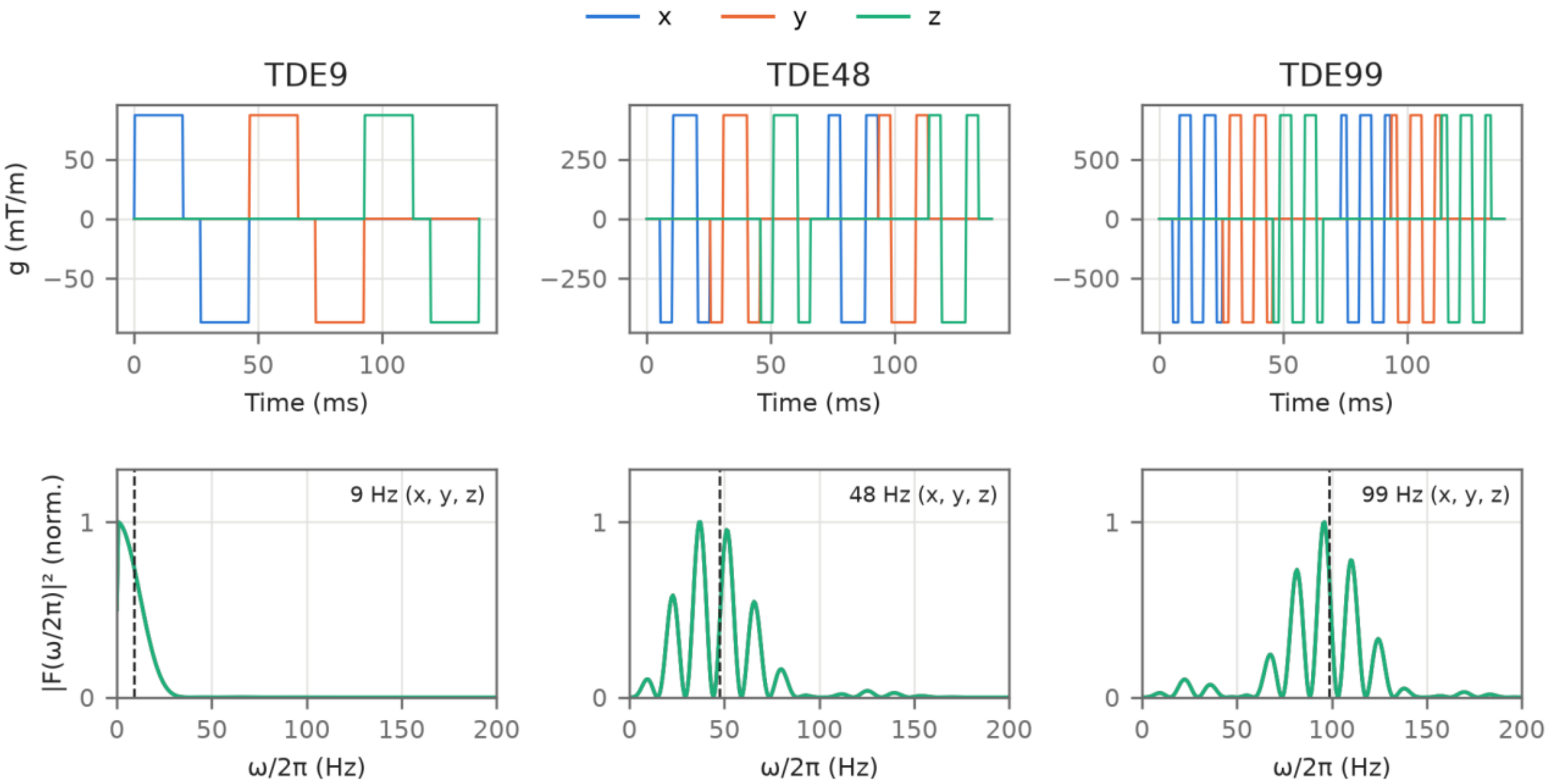

***Figure S1.*** *Gradient waveforms and dephasing power spectrum for Triple Diffusion Encoding (TDE) waveforms. Each waveform has identical spectral content across axes. Dashed lines mark the spectral centroid which match the Linear Tensor Encoding waveforms used in the study.*

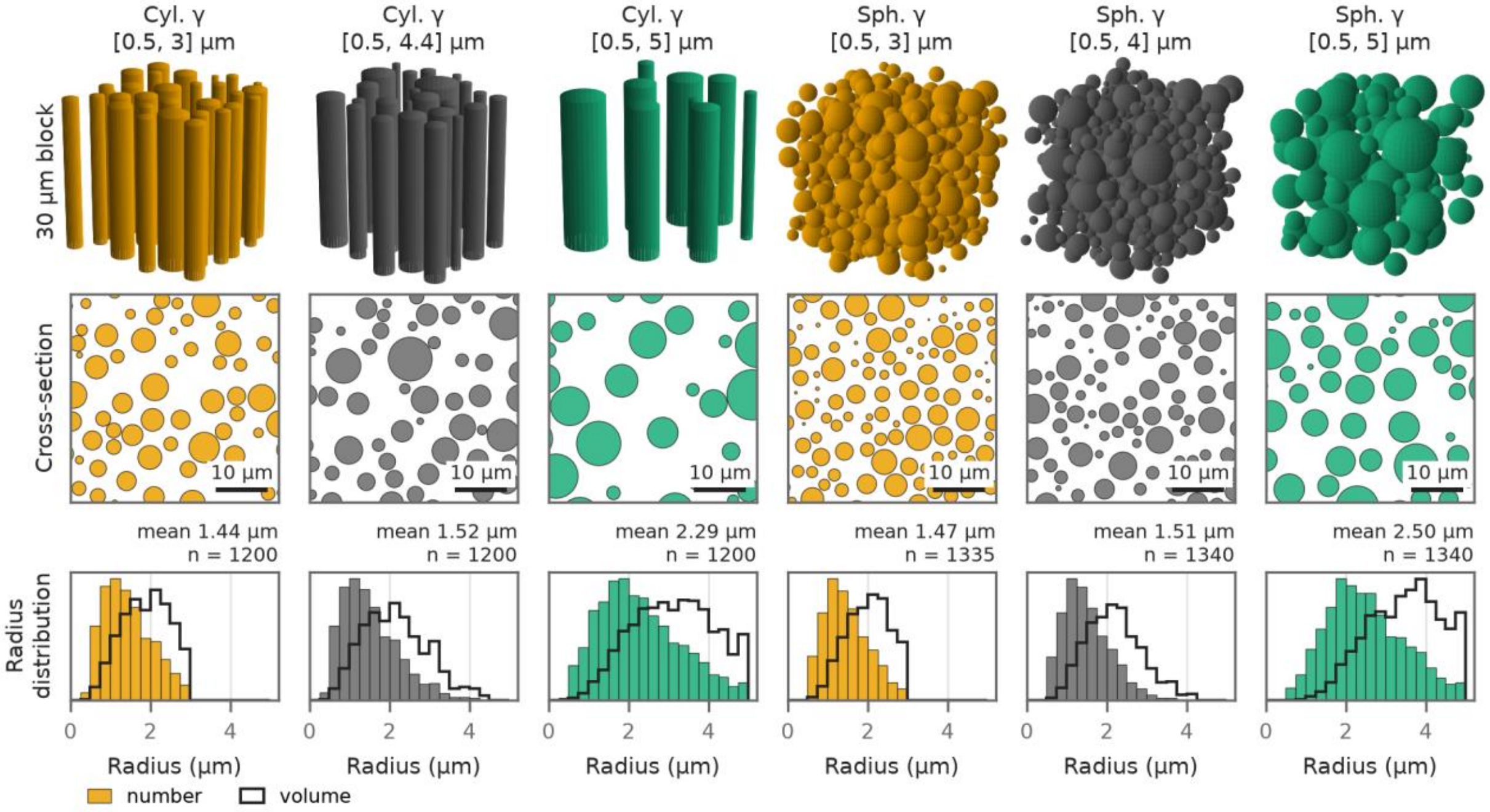

***Figure S2.*** *Substrates with periodic boundary conditions used for Monte Carlo simulations: impermeable cylinders and spheres with gamma-distributed radii. Layout and colors match those in Figures 2 and 3. Top row: 3D view of a 30 µm block. Middle row: reduced cross-section. Bottom row: radius and volume histogram.*

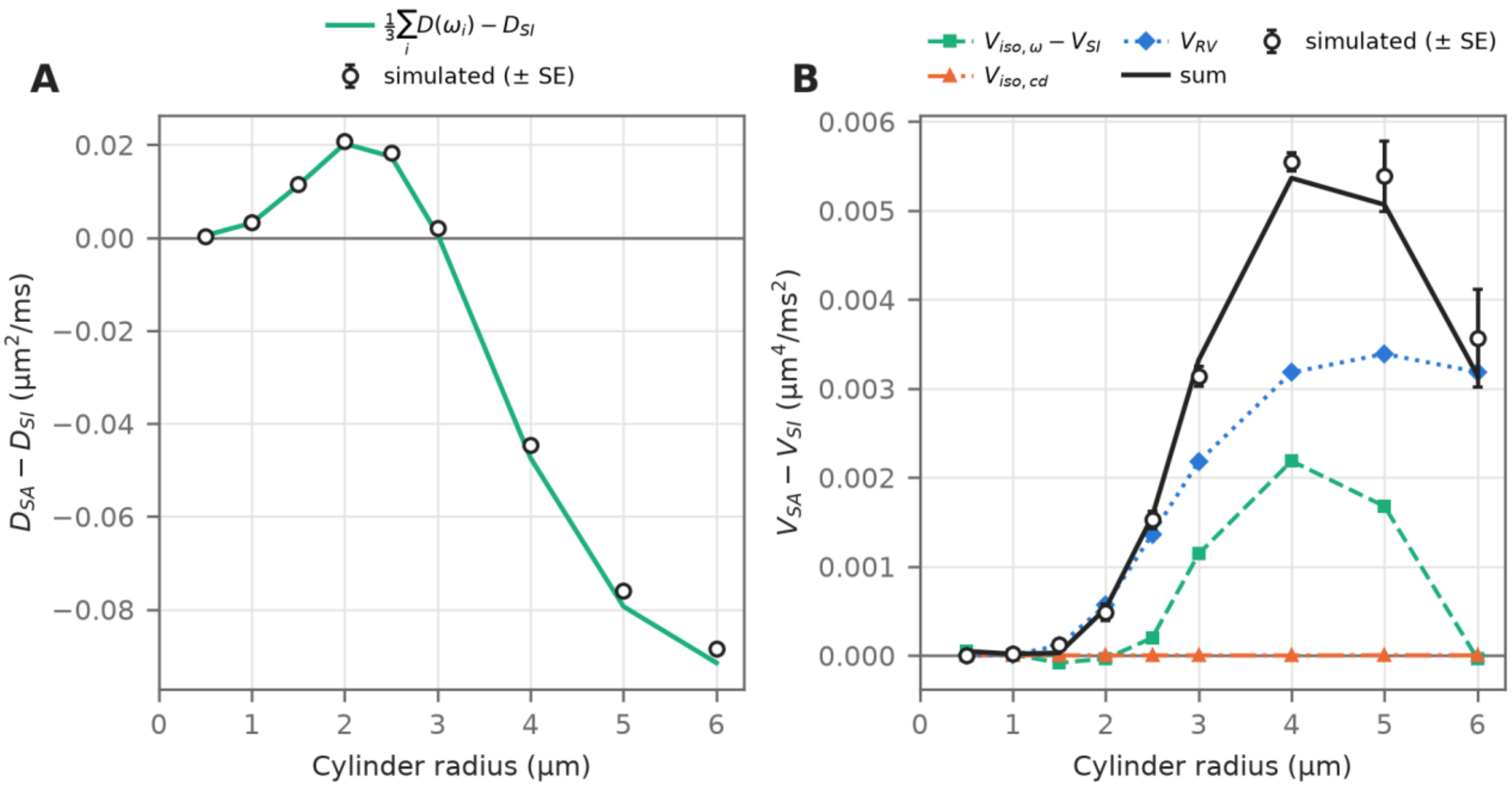

***Figure S3.*** *Diffusivity and diffusional variance bias due to spectral anisotropy in uniform cylinders with varying radii. A – Simulated diffusivity differences between STEs (circles) with theoretical bias from Eq. 13 (green). B – Simulated diffusional variance differences between STEs (circles) with each term in Eq. 16 and their summation shown in black. In these simulations, there is no variance in compartmental diffusivities and the non-zero* $V_{iso,\omega} - V_{iso}(\omega_{SI})$ *stems from microscopic diffusional variance from breakdown of the Gaussian phase approximation as radii become large.*